\documentclass[11pt,a4paper]{article}
\usepackage[T1]{fontenc}
\usepackage{lmodern}
\usepackage{amsmath,amssymb,amsthm}
\usepackage[a4paper,left=29mm,right=29mm,top=24mm,bottom=25mm]{geometry}
\usepackage{microtype}
\usepackage[unicode,hidelinks]{hyperref}
\hypersetup{
  pdftitle={Separating Binary Words with O(n\string^(1/3) log\string^2 n) States},
  pdfauthor={Tomasz Kazana},
  pdfsubject={An upper bound for deterministic word separation},
  pdflang={en}
}
\newtheorem{theorem}{Theorem}
\newtheorem{lemma}{Lemma}
\title{Separating Binary Words with \(O(n^{1/3}\log^2 n)\) States}
\author{Tomasz Kazana\\[2pt]\normalsize University of Warsaw}
\date{December 3, 2026}

\begin{document}
\maketitle

\begin{abstract}
Any two distinct binary words of length \(n\) can be separated by a
deterministic finite automaton with \(O(n^{1/3}\log^2 n)\) states.
The proof uses a low-degree polynomial to distinguish the sets of positions
at which a short pattern occurs in the two words.
I obtained this result with substantial AI assistance. I provided the general
direction and mathematical intuition, and ChatGPT developed the details
of the proof. I take responsibility for the full version of this work.
The present preprint should be read with some caution, as it may still
require corrections.
\end{abstract}

\section{Introduction}

In 1986, Goral\v{c}\'{\i}k and Koubek asked how many states a deterministic
finite automaton needs to accept exactly one of two given words of length
\(n\). They proved that \(o(n)\) states suffice in the worst
case~\cite{gk}. In 1989, Robson improved the bound to
\(O(n^{2/5}(\log n)^{3/5})\)~\cite{robson}. Chase obtained
\(O(n^{1/3}(\log n)^7)\) in 2020, with the result published in
2021~\cite{chase}. In 2026, Xu reduced the exponent of the logarithm to
\(7/3\)~\cite{xu}. The following bound reduces it to \(2\).

\begin{theorem}\label{thm:main}
There is an absolute constant \(C\) such that, for every \(n\ge1\) and
every pair of distinct words \(u,v\in\{0,1\}^n\), a deterministic finite
automaton with at most \(C n^{1/3}(\log(2n))^2\) states accepts exactly
one of \(u,v\).
\end{theorem}

\section{Moduli and moments}

Unqualified logarithms are to base two.

\begin{lemma}\label{lem:modulus}
For every nonzero integer \(D\), there is an integer \(r\ge2\) such
that \(r\nmid D\) and \(r=O(\log(2+|D|))\).
\end{lemma}

\begin{proof}
Put \(k=\lceil\log_4(2|D|)\rceil\). If every integer from \(1\) to \(2k+1\)
divided \(D\), then
\[
 |D|\int_0^1 x^k(1-x)^k\,dx
   =\sum_{j=0}^k(-1)^j\binom{k}{j}\frac{|D|}{k+j+1}
\]
would be an integer. Yet the left-hand side is positive and at most
\(|D|4^{-k}\le1/2\), since \(x(1-x)\le1/4\) on \([0,1]\).
Thus some \(2\le r\le2k+1\) does not divide \(D\).
\end{proof}

\clearpage
A set of integers is \emph{\(d\)-separated} if any two distinct elements
differ by at least \(d\).

\begin{lemma}\label{lem:moment}
Let \(1\le d\le N\) be integers, and let \(A,B\) be distinct
\(d\)-separated subsets of \(\{0,\ldots,N\}\). For some nonnegative integer
\(j=O\bigl(\sqrt{(N/d)\log(2N)}\bigr)\),
\[
       \sum_{a\in A}a^j\ne\sum_{b\in B}b^j .
\]
For \(j=0\) each summand is \(1\), including at zero.
\end{lemma}

\begin{proof}
It suffices to find a polynomial \(P\) of the stated degree whose sums over
\(A\) and \(B\) differ. At least one of its monomials then has different
sums as well. Delete the common elements and translate the smallest remaining
element to zero. A polynomial in the translated variable has the same degree
in the original variable. Interchanging \(A,B\) if necessary, we now have
\(0\in A\) and \(A\cap B=\varnothing\). We will make \(P(0)=1\) and the
total contribution from the other points smaller than \(1\) in absolute value.

\smallskip\noindent
\emph{A polynomial that decays away from zero.}
For \(0<s\le N\) we need a polynomial \(K_s\) of degree \(O(\sqrt{N/s})\)
such that
\begin{equation}\label{eq:kernel}
  K_s(0)=1,\qquad
  0\le K_s(x)\le\min\!\left(1,\frac{s}{2x}\right)
  \quad (0<x\le N).
\end{equation}
Set \(R_0(y)=y\) and \(R_{h+1}(y)=4R_h(y)(1-R_h(y))\).
On \([0,1]\) each \(R_h\) takes values in \([0,1]\) and
\(R_{h+1}\le4R_h\), so \(R_h(y)\le\min(1,4^hy)\). The recurrence also
gives \(\deg R_h=2^h\), \(R_h(0)=0\), and \(R_h'(0)=4^h\).
Choose the least \(h\) with \(4^h\ge2N/s\) and set
\[
    K_s(x)=\frac{R_h(x/N)}{4^h x/N}.
\]
Cancelling \(x\) gives a polynomial with value \(1\) at zero.
The bound on \(R_h\) gives~\eqref{eq:kernel}, and \(4^h<8N/s\) gives the
degree bound.

\smallskip\noindent
\emph{Separating the two sums.}
Write \(S=A\cup B\), \(L=\lceil\log(4N^2)\rceil\), and \(a=dL\).
If \(a\ge N\), use \(P(x)=\prod_{t\in S\setminus\{0\}}(1-x/t)\).
The spacing bounds its degree by \(O(N/d)\), within the claimed bound
because \(N/d\le L\). Suppose now that \(a<N\).

Start with \(K_a(x)^L\). For each \(t\in S\cap[d,a)\), multiply by
\[
           G_t(x)=(1-x/t)K_t(x).
\]
This factor equals \(1\) at zero, vanishes at \(t\), and satisfies
\(\lvert G_t\rvert\le1\) on \([0,N]\). Indeed, for \(x\le t\) both
factors have absolute value at most \(1\). For \(x>t\), use
\(\lvert1-x/t\rvert\le x/t\) and \(K_t(x)\le t/(2x)\).
There is at most one point \(e\in S\cap(0,d)\), since \(0\in A\) and
\(B\) is \(d\)-separated. If it exists, multiply also by \(1-x/e\),
whose absolute value is at most \(N\) because \(e\ge1\).

The resulting \(P\) equals \(1\) at zero and vanishes at every other
point of \(S\) below \(a\). On \([a,N]\), \eqref{eq:kernel} gives
\(K_a\le1/2\), so \(\lvert P\rvert\le N2^{-L}\le1/(4N)\).
There are at most \(N\) positive points, so their total contribution
to the difference of the sums has absolute value at most \(1/4\).

Finally, each interval \([id,(i+1)d)\) contains at most two points of
\(S\). For \(i\ge1\), each corresponding \(G_t\) has degree
\(O(\sqrt{N/(id)})\). Their total degree is \(O(\sqrt{(N/d)L})\), since
\(\sum_{i=1}^L i^{-1/2}\le2\sqrt L\). The degree of \(K_a^L\) is
\(O(L\sqrt{N/a})=O(\sqrt{(N/d)L})\) as well.
\end{proof}

\clearpage
\section{Proof of Theorem~\ref{thm:main}}

Set \(\ell=\log(2n)\) and \(d=\lceil n^{1/3}\ell\rceil\).
Index positions from zero, and let \(i\) be the first position where
\(u\) and \(v\) differ. If \(i<2d-1\), an automaton skips \(i\)
symbols and uses the next symbol to choose between two absorbing states.
This takes \(i+3=O(d)\) states. Henceforth \(i\ge2d-1\).

\smallskip\noindent
\emph{Choosing a pattern.}
Let \(z\) be the common string of \(m=2d-1\) symbols immediately before
position \(i\). At least one of \(z0,z1\) has no period smaller
than \(d\)~\cite{robson}. Indeed, if \(z0\) had period \(r<d\) and
\(z1\) had period \(s<d\), comparison at positions a period apart would give
\[
      0=z_{m-r}=z_{m-r-s}=z_{m-s}=1 ,
\]
where all three subscripts lie in \(z\) because \(r+s\le 2d-2\).
Take such a pattern \(w\), of length \(2d\), and let \(A,B\) be the
sets of starting positions of its occurrences in \(u,v\), respectively.
They differ at position \(i-m\). Each is \(d\)-separated, since two
occurrences less than \(d\) positions apart would give \(w\) a period
smaller than \(d\).

\smallskip\noindent
\emph{Choosing a residue class.}
By Lemma~\ref{lem:moment} with \(N=n\), some
\(j=O(\sqrt{(n/d)\ell})=O(n^{1/3})\) gives a nonzero integer
\[
        D=\sum_{a\in A}a^j-\sum_{b\in B}b^j,
        \qquad |D|\le2(n+1)n^j.
\]
Following Chase~\cite{chase}, reduce this difference modulo a small
integer. Lemma~\ref{lem:modulus} gives \(r\nmid D\) with
\(r=O((j+1)\ell)=O(d)\). Let \(p=r\lceil 2d/r\rceil\), so
\(2d\le p<2d+r\). Some residue class modulo \(p\) must contain
different numbers of elements of \(A\) and \(B\). Otherwise, since
\(x^j\bmod r\) is constant on each class, the two sums defining \(D\)
would agree modulo \(r\).

\smallskip\noindent
\emph{Counting occurrences.}
Choose such a class \(b\bmod p\), with \(0\le b<p\). Its two counts
differ by a nonzero integer \(\Delta\) with \(|\Delta|\le n\).
By Lemma~\ref{lem:modulus}, some \(q=O(\ell)\) does not divide \(\Delta\).
The automaton skips \(b\) symbols, then reads blocks of \(p\) symbols.
In each block it compares the first \(2d\) symbols with \(w\), recording
their agreement in one bit. Upon reading the \(2d\)-th symbol, it increments
a counter modulo \(q\) if all comparisons matched. Thus a match in the
last block counts even if the input ends before that block is complete.
The final counters differ modulo \(q\), so accepting the counter value
obtained on \(u\) separates the words. The initial skip takes \(b\) states.
The block position, the agreement bit, and the counter take at most \(2pq\)
more, giving \(b+2pq=O(d\ell)=O(n^{1/3}\ell^2)\) states.
\hfill\(\square\)

\end{document}